# Domain as a service in self-evolving ocean acoustic agents: Application and practice

Cheng Chen[1,2,a)] Hanyue Wang[1,2] Jinge Xia[1,2]

[1]School of Marine Science and Technology, Northwestern Polytechnical University, Xi’an 710000, China

[2]Key Laboratory of Ocean Acoustics and Sensing, Ministry of Industry and Information Technology, Xi’an 710072, China

**Abstract:** Open-ended ocean acoustic questions require answers supported by coordinated knowledge, models, and simulation. This Letter presents a self-evolving agent organized through domain as a service: it interprets questions, executes acoustic simulations, returns evidence-linked answers, and registers validated candidates for reuse. Real-environment cases examine Arctic half-channel propagation, seasonal western Pacific surface ducts, and reliable acoustic paths. A multipath vessel example with a 32-element bottom array yields 59/59 detections without added noise and 116.72 m tracked-range RMSE; at 15 dB per element, detection is 76.27% and RMSE is 107.53 m. The workflow unifies question answering, simulation, and evidence-governed self-updating.

## 1. Introduction

Ocean acoustic analysis increasingly begins with an open-ended question rather than a fixed numerical configuration. A single question can require bathymetric and oceanographic retrieval, sound-speed profile construction, propagation-model selection, array-signal synthesis, detection, and interpretation. Each stage has its own assumptions and failure modes. Ray, normal-mode, and parabolic-equation models embody different approximations, and an apparently complete numerical pipeline can therefore still answer the wrong physical question (Jensen et al., 2011; Etter, 2018; Collins, 1993). The challenge is not only to execute a solver, but also to preserve provenance and evaluate whether the resulting evidence supports the requested conclusion.

Machine learning has expanded the available acoustic operators, including learned propagation surrogates and environmental inversion models (Bianco et al., 2019; Wang et al., 2026; Yue et al., 2026). These operators are most useful when their applicable domain and validation evidence remain attached to their invocation. General-purpose agent techniques provide complementary mechanisms: retrieval-augmented generation connects outputs to external sources (Lewis et al., 2020), knowledge graphs represent structured domain relations (Hogan et al., 2021), and reasoning–acting loops interleave planning with tool observations (Yao et al., 2023). However, a fixed tool workflow does not by itself acquire new reusable acoustic capabilities, and unconstrained generation of a new function is not evidence that the function is correct.

This Letter uses domain as a service (DaaS) to describe a self-evolving ocean acoustic agent in which domain knowledge, numerical models, signal-processing operators, and verification rules share a service-oriented interface. For an open-ended question, the agent produces two coupled outputs: a technical answer and, when numerical analysis is required, a simulation package that supplies numerical evidence for that answer. Task practice then supports governed self-updating: a validated candidate operator or knowledge item becomes reusable after execution-based checks, duplicate and priority review, and versioned registration. Self-evolution is the resulting expansion of service capability, not a change to the underlying physics solvers or acceptance of generated text as validated knowledge. We examine the implementation through three propagation questions and a multipath vessel-localization question. The contribution is an architecture that unifies open-ended question answering, simulation, and evidence-governed service evolution within one auditable workflow.

## 2. Self-evolving domain-service architecture

The implementation separates open-ended question answering from domain execution while keeping the two evidence-linked. The orchestrator identifies the requested explanation or quantity, resolves environmental and geometric entities, and determines whether existing knowledge can support an answer. If numerical evidence is required, it forms and executes a simulation plan; if a direct answer is supportable, unnecessary simulation is avoided. Figure 1(a) shows how question requirements become service calls and how answers, fields, detections, metrics, and limitations remain attached to the same run record. A failed consistency check triggers replanning rather than being hidden by a fluent answer.

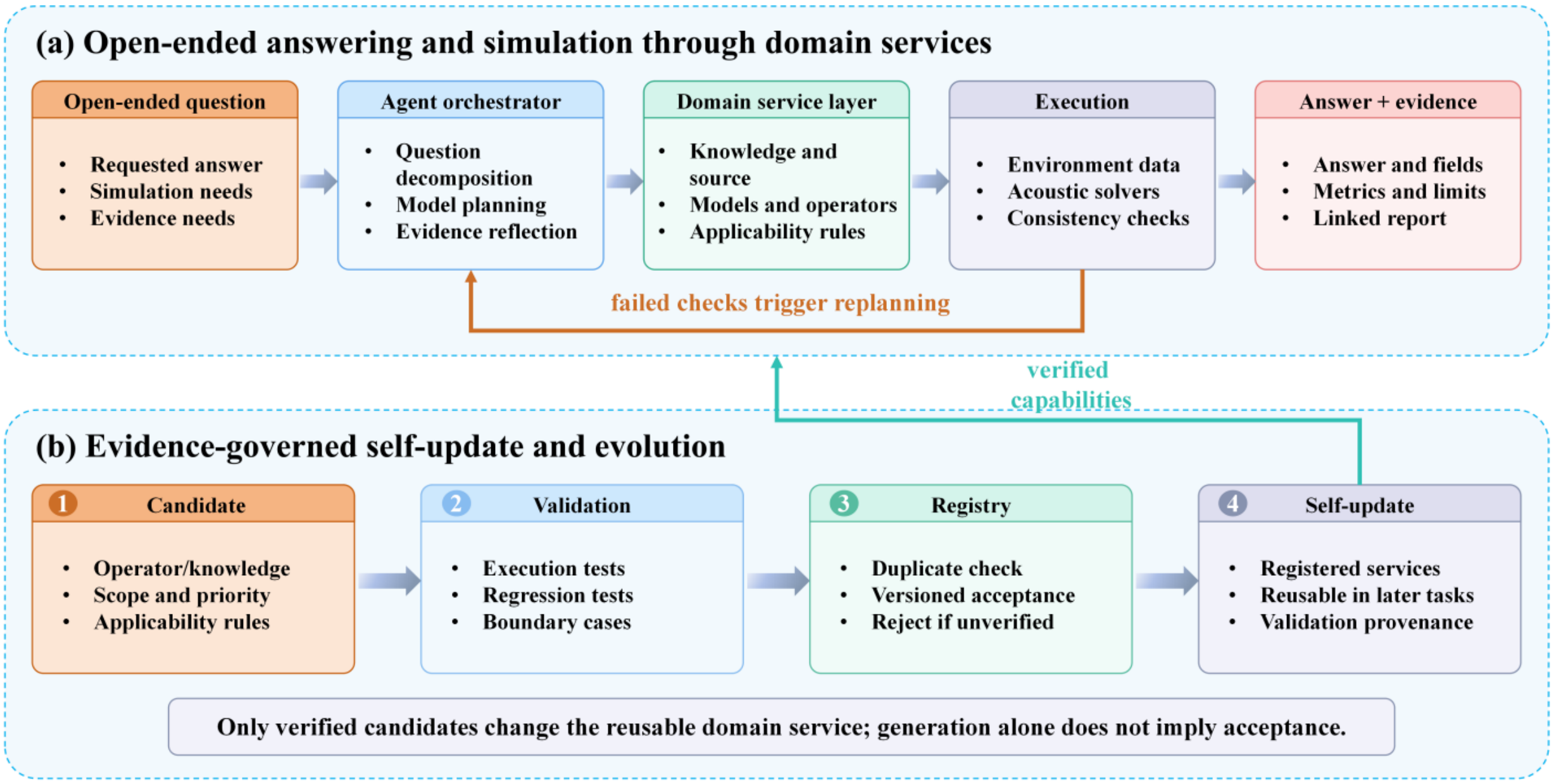

Fig. 1. Open-ended answering, simulation, and self-updating in a self-evolving ocean acoustic agent. (a) The orchestrator interprets a question, invokes registered knowledge and simulation services as needed, and returns an evidence-linked answer. (b) Validated products of task practice trigger a versioned service self-update only after testing, duplicate and priority review, and acceptance.

## *2.1. Open-ended answering and domain services*

An open-ended input is not forced into a fixed task label. The orchestrator extracts the physical target, environment, constraints, and evidence needed to make the question answerable. A conceptual question can be answered from validated domain knowledge with its scope stated; a question about a specific environment, frequency, geometry, or detection condition invokes the relevant simulation and processing services. The final response therefore contains both an interpretable answer and the provenance required to judge it, rather than merely returning a solver file or an unsupported narrative.

A registry entry carries a capability identifier, callable interface, applicability conditions, provenance, version, and validation state. Knowledge services include acoustic concepts, model-selection rules, and links to environmental sources. Model services encapsulate propagation solvers, while operator services provide vessel-source synthesis, beamforming, tracking, and scientific plotting. Verification services check units, dimensions, numerical finiteness, path availability, array geometry, and processing-band consistency. This abstraction lets the orchestrator select a RAM parabolic-equation calculation when range-dependent wave effects and surface-duct leakage are central, or a Bellhop calculation when arrival geometry and ray-based path structure are the requested observables. The registry does not make the two models interchangeable.

The domain-service layer is supported by a marine-acoustic knowledge graph and a task-oriented scientific tool library. Constructed from domain literature and simulation records, the knowledge graph contains 6,897 entities and 20,420 relations, covering acoustic models, physical parameters, environmental factors, equipment, marine regions, and acoustic propagation phenomena. It provides domain knowledge and parameter constraints for task interpretation, workflow planning, model selection, and result analysis. The tool library encapsulates simulation configuration, environmental data processing and model construction, acoustic propagation modeling, acoustic signal processing, and target ranging and tracking as callable domain services. Together, these knowledge and computational resources form the domain-specific foundation of the DaaS framework.

DaaS therefore differs from simply placing a language model in front of a solver. A language model can propose a decomposition, but the service contract determines which environmental data and solver options are admissible. Returned artifacts are part of the evidence object, not auxiliary files detached from the conclusion. In particular, model labels, source depths, terrain provenance, and analysis windows accompany numerical metrics. This design makes later reflection and independent rechecking possible.

### *2.2. Evidence-governed self-update and evolution*

Figure 1(b) defines the self-update loop following question answering and simulation. A completed task can produce a candidate operator, a reusable plotting template, a model-routing rule, or a documented acoustic relation. The candidate first receives an explicit scope and priority. It is then exercised on real inputs and, where available, against unit tests, regression cases, reference solutions, or paired physical baselines. Duplicate detection prevents repeated registration of an existing capability; priority rules allow a validated domain-specific implementation to take precedence over a generic alternative. Self-update means changing the versioned service registry, and it is permitted only when the required evidence is complete. Otherwise, the candidate remains local to the run or is rejected.

As an implementation-level self-update check, the registered signal-processing service now exposes match_multipath_range, constant_velocity_range_track, and mvdr_beamform_vla alongside its earlier operators. Five unit tests covering acoustic-concept registration, MVDR angle recovery, dual-angle range interpolation, constant-velocity tracking, and input validation passed in the service environment. These tests establish the reproducibility of specific reusable functions, not their universal scientific validity.

Self-evolution is the cumulative expansion of answering and simulation capability produced by these auditable updates. The process is deliberately narrower than unrestricted self-modification: it does not update neural weights, infer physical correctness from plausible code, or allow a successful single case to establish universal validity. The present cases exercise registered environmental, propagation, MATLAB, array-processing, and tracking capabilities; they are not a controlled benchmark of question-answering accuracy or a proof that every future candidate will be validated correctly.

## 3. Application practice

Four preserved simulation workflows were used to test whether the service chain could span contrasting acoustic questions. ETOPO1 supplied actual bathymetric profiles (Amante and Eakins, 2009), and World Ocean Atlas 2018 temperature and salinity supplied climatological sound-speed environments (Locarnini et al., 2018; Zweng et al., 2018). Table 1 summarizes the cases. These are model results driven by real-environment data products, not in situ measurements or sea-trial validation.

Table 1. Application cases and evidence produced by the domain-service workflows.

| Case | Model and environment | Principal configuration | Representative evidence |
| --- | --- | --- | --- |
| Arctic half channel | Bellhop; winter WOA18 and ETOPO1 | 100 Hz; 50 m source; 100 km | Near-surface versus deep mean TL: 85.83 versus 112.42 dB |
| Surface ducts | RAM 2D; winter/summer WOA18 and ETOPO1 | 100, 300, 1000 Hz; 30 m source; 100 km | Upper-200 m TL $\leq$ 100 dB area fraction at 1000 Hz: 62.58% winter, 15.22% summer |

| Case | Model and environment | Principal configuration | Representative evidence |
| --- | --- | --- | --- |
| Reliable acoustic path | Bellhop; annual WOA18 and ETOPO1 | 300 Hz; bottom source at 3007 m; 50 km | Near-surface valid samples with TL ≤ 100 dB: 41.45% |
| Vessel localization | Sparse Bellhop arrivals; annual WOA18 and ETOPO1 | 20 km start; 4 m/s; 32 elements at 4 m spacing | 15 dB/element: 45/59 detections; 107.53 m tracked-range RMSE |

### *3.1. Propagation cases*

The Arctic half-channel case used a 100 km winter transect from 80.0°N, 150.0°E to 80.9°N, 150.0°E. Bellhop computed 100 Hz transmission loss (TL) for a 50 m source on a 0.25 km range grid with 501 receiver depths. The near-surface region was defined as depths no greater than 300 m and ranges of at least 20 km; the deep comparison used depths of at least 1000 m over the same ranges. This ray-based calculation was retained as a structural diagnostic, with its low-frequency approximation addressed explicitly in the limitations.

The western Pacific surface-duct case used a 100 km transect from 20.0°N, 145.0°E to 20.0°N, 145.9°E. Two-dimensional RAM calculations at 100, 300, and 1000 Hz paired winter and summer sound-speed profiles with a 30 m source. Seasonal–frequency behavior was quantified by the fraction of grid points with TL no greater than 100 dB within the upper 200 m and between 10 and 80 km. The reliable-acoustic-path case used the annual profile over a 50 km transect in the same region. A 300 Hz source was placed 30 m above the local bottom, at 3007 m depth, and near-surface TL was evaluated at approximately 20.25 m. By acoustic reciprocity, the computed TL also applies to the corresponding near-surface-source/bottom-receiver geometry in the same static environment. These metrics are area or sample fractions for the stated grids, not detection probabilities.

### ***3.2. Multipath vessel detection and tracking***

The South China Sea example connected propagation and array processing. The 20.035 km ETOPO1 transect ran from 15.0°N, 115.0°E to 15.0°N, 115.1865°E; the annual WOA18 profile used the nearest stored grid match at 14.5°N, 115.5°E. A registered MATLAB vessel_noise_synth operator generated the steady Oscar Dyson source, including a 1.9 Hz shaft rate, a 9.5 Hz blade-passing frequency, machinery components at 120 and 240 Hz, continuous-spectrum radiation, and modulation. The source moved radially inward from 20 km at 4 m/s for a 120 s analysis record at 20 m depth. A 32-element vertical array with 4 m spacing was centered at 4221.19 m near the bottom. Signals were sampled at 2000 Hz and processed from 0.5 to 190 Hz, below the 190.90 Hz spatial-alias limit calculated from the array spacing and local sound speed. Direction of arrival (DOA) was measured from the vertical array axis, with 90° denoting the horizontal direction.

Actual ETOPO1 terrain and annual WOA18 sound speed informed Bellhop geometric arrivals. To avoid an excessive receiver grid, each channel call used only the array-center receiver. Three range snapshots at 20.000, 19.750, and 19.528 km were paired with eight frequency nodes from 5 to 180 Hz. Arrival-angle geometry supplied inter-element delays, and quasi-static interpolation between snapshots formed the moving time-domain array record. This is a sparse, two-dimensional engineering channel approximation rather than a full-wave time-domain solution.

LOFAR analysis used 4 s frames, a 2 s hop, and an 8192-point fast Fourier transform. Shaft-rate harmonics and blade-rate line families were combined with a 3 dB line-detection threshold. Registered conventional vertical-array beamforming fused stable line frequencies. Because direct and surface-reflected angles were too close for robust discrimination in this environment, range measurements used joint matching of direct and bottom-reflected arrival angles, interpolated among the three acoustic models. A constant-velocity Kalman tracker operated only on the resulting dual-angle range sequence; the 120 Hz Doppler estimate was retained for diagnosis and did not drive the reported track. Performance was summarized by detected-frame fraction, DOA root-mean-square error (RMSE), and tracked-range RMSE over all 59 frames.

Noise tests used one fixed realization comprising spatially correlated red surface noise, independent local element noise, and distant-shipping tones at 43, 86, and 129 Hz. Per-element input SNR was scaled relative to the clean multipath root-mean-square amplitude; the same realization was reused across SNR conditions to isolate threshold behavior rather than estimate population statistics.

## 4. Results and discussion

Figure 2 links each representative TL field to its sound-speed structure and actual terrain. Low TL is shown in yellow and high TL in blue, so warmer colors indicate stronger received energy. The cases demonstrate why a common service interface must preserve, rather than erase, model and environment differences.

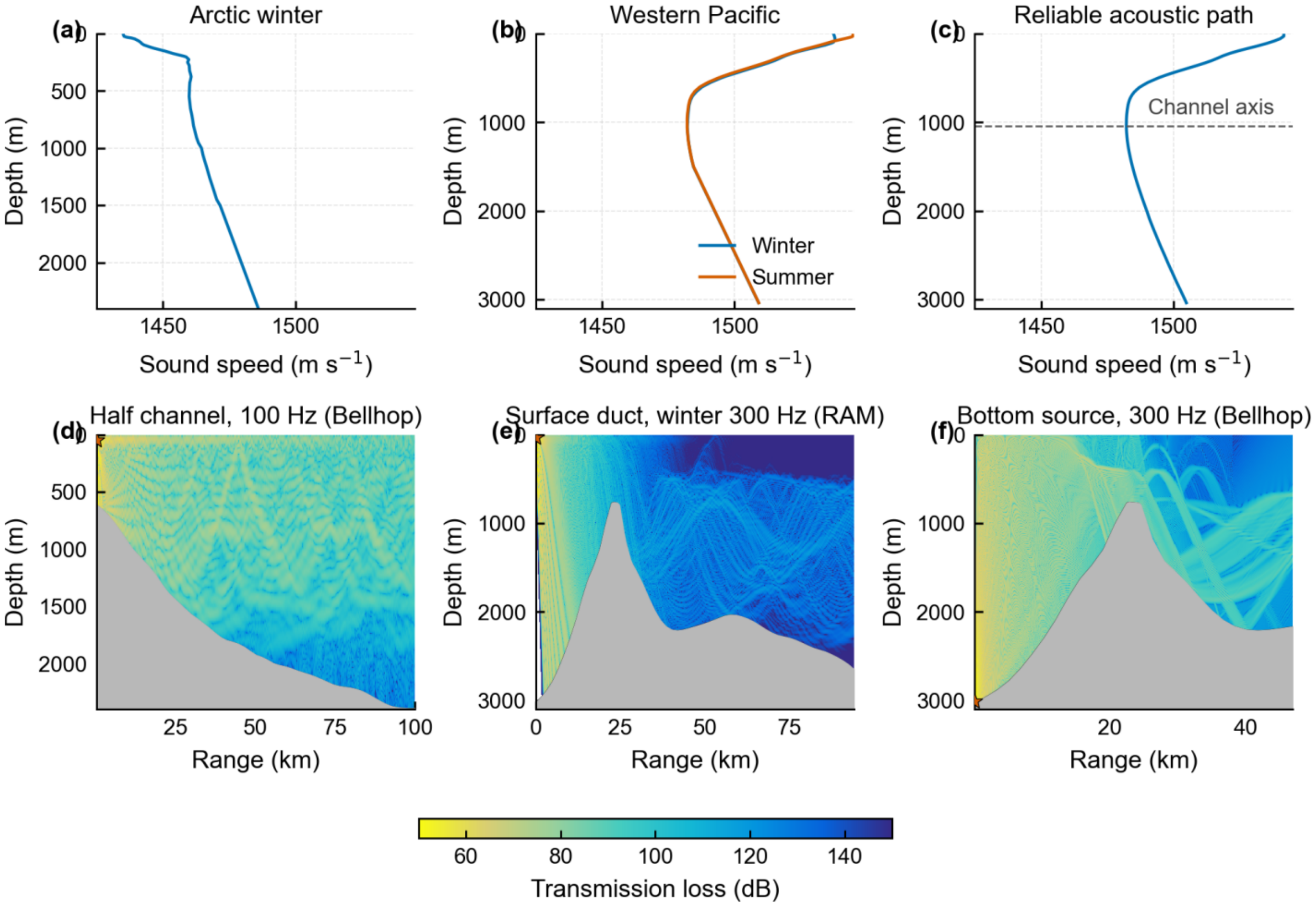

Fig. 2. Sound-speed profiles and representative propagation fields. (a) Arctic winter profile; (b) western Pacific winter and summer profiles; (c) annual western Pacific profile with channel axis. (d) Arctic 100 Hz Bellhop field for a 50 m source; (e) winter 300 Hz RAM field for a 30 m source; (f) 300 Hz Bellhop field for a source 30 m above the bottom. Black lines and gray regions denote actual ETOPO1 terrain. Yellow denotes lower TL and stronger energy; blue denotes higher TL.

### *4.1. Propagation mechanisms across tasks*

For the Arctic profile, 87.61% of adjacent sound-speed samples were nondecreasing with depth and the minimum speed was 1435.03 m/s at 7.5 m, consistent with an upward-refracting near-surface structure. Beyond 20 km, mean TL was 85.83 dB in the upper 300 m and 112.42 dB at depths of 1000 m or greater, a 26.58 dB difference. The fraction of near-surface samples with TL no greater than 100 dB was 97.43%. These values quantify the half-channel concentration visible in Fig. 2(d), while remaining conditional on the 100 Hz ray approximation.

The RAM surface-duct results show a strong frequency dependence and a season dependence that changes with frequency. Winter area fractions with TL no greater than 100 dB were 7.22%, 11.33%, and 62.58% at 100, 300, and 1000 Hz, respectively; corresponding summer values were 6.43%, 8.07%, and 15.22%. Winter and summer differed by only 0.79 percentage points at 100 Hz but by 47.35 points at 1000 Hz. The large seasonal contrast at 1000 Hz should not be generalized to the lower-frequency cases. This result supports routing surface-duct questions to a wave-based model that retains leakage and interference rather than relying on a purely geometric trapping criterion.

For the bottom-source reliable-path case, the sound-speed minimum occurred at 1045 m. Among valid near-surface ray samples, mean and median TL were 106.90 and 109.73 dB, and 41.45% had TL no greater than 100 dB. Valid samples extended to 47 km. The upward-refracting paths in Fig. 2(f) connect the near-bottom source to the near-surface region without requiring a surface reflection. The threshold fraction describes the modeled field coverage; it is not a guarantee of reliable detection under noise or environmental mismatch.

### *4.2. Propagation-induced waveform changes and tracking*

Figure 3(a) shows actual Bellhop eigenrays through the ETOPO1/WOA18 environment in a full-depth view, including representative higher-order paths and the real seafloor profile. At the initial 120 Hz snapshot, Bellhop returned 18 arrivals; Fig. 3(b) isolates the four strongest early paths for readability. These arrivals spanned 14.23 ms, whereas the complete arrival set extended the delay spread to 15.165 s. Direct-path TL was 79.33 dB, coherent multipath TL was 96.47 dB, and the incoherent multipath-to-direct energy ratio was 5.02 dB. Normalized waveform correlation decreased from 0.644 between source and direct reception to 0.178 between source and multipath reception; direct and multipath receptions had correlation 0.247. The peak-normalized spectra in Fig. 3(c) confirm that multipath changed the received spectral shape as well as the waveform, while the direct–bottom-reflected angle separation supplied the observable used for ranging.

Figure 3(d) shows LOFAR power spectral density relative to its own maximum rather than an absolute pressure level; Figs. 3(e) and 3(f) show the no-noise track and noise sensitivity. Without added noise, all 59 frames were detected. DOA RMSE was 0.724°, raw dual-angle range RMSE was 132.80 m, and tracking reduced range RMSE to 116.72 m. At 15 dB input signal-to-noise ratio (SNR) per element, 45 of 59 frames were detected (76.27%), DOA RMSE was 0.467°, raw range RMSE was 127.17 m, and tracked-range RMSE was 107.53 m. The smaller direction error relative to the no-noise case reflects this single realization and the subset of detected frames; it should not be interpreted as a general noise benefit.

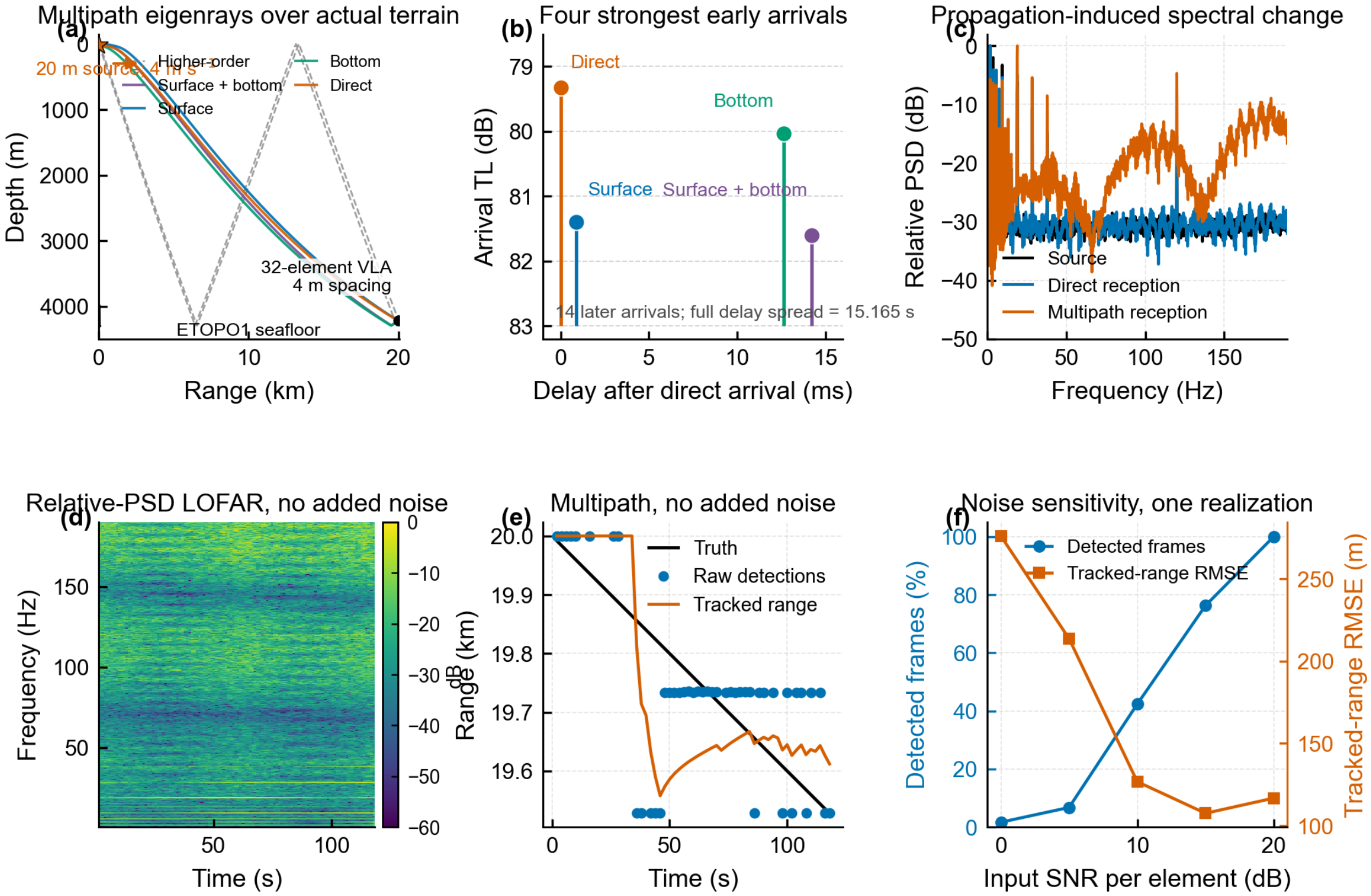

Fig. 3. South China Sea environment, multipath propagation, vessel detection, and tracking. (a) Actual Bellhop eigenrays at 20 km and 120 Hz through the ETOPO1/WOA18 environment. The full-depth view shows four key path types in color and two higher-order paths as dashed lines over the real seafloor profile, without an inset. (b) Delay and TL of the four strongest early arrivals, selected from the 18 actual arrivals; the full delay spread is annotated. (c) Source, direct-received, and multipath-received spectra at the array-center element, each normalized to its own maximum. (d) LOFAR power spectral density relative to its maximum (0 to −60 dB) without added noise. (e) True, raw detected, and tracked ranges without added noise. (f) Detected-frame fraction and tracked-range RMSE versus per-element input SNR for one noise realization; low-SNR errors are diagnostic because detections are sparse.

### ***4.3. Noise sensitivity and limitations***

Detected-frame fractions at 0, 5, 10, and 20 dB per element were 1.69%, 6.78%, 42.37%, and 100%, respectively. Corresponding tracked-range RMSE values were 275.97, 213.60, 126.72, and 116.74 m. A noise-only run produced detections in 3 of 59 frames. This is a false-alarm frame fraction for the implemented threshold and this realization, not a Monte Carlo false-alarm probability. Low-SNR localization errors are especially uncertain because very few frames satisfy the detector.

Several boundaries constrain interpretation. All propagation calculations are two-dimensional and omit horizontal refraction. The Arctic 100 Hz Bellhop result is a ray-based structural approximation that warrants parabolic-equation cross-checking. Climatological sound speed and ETOPO1 bathymetry are not concurrent in situ observations. The vessel channel uses three range snapshots and eight frequency nodes, so it cannot reproduce full-wave dispersion, continuous time-varying interference, or three-dimensional scattering. Each SNR condition has one noise realization, and no confidence intervals are claimed. At 15 dB, the terminal speed estimate was 1.921 m/s against the 4 m/s truth, revealing persistent bias in the short dual-angle range sequence; the range result must not be presented as accurate speed estimation.

The experiments also do not isolate the benefit of self-evolution from that of the underlying solvers. They demonstrate service composition and evidence production, not autonomous scientific discovery. A broader evaluation should include fixed-workflow controls, independent solver cross-validation, repeated noise trials, environmental mismatch, and prospective tests of newly registered operators. Such tests are necessary before treating registry growth as a reliable measure of scientific capability.

## 5. Conclusion

A self-evolving ocean acoustic agent can organize open-ended question answering, simulation, and self-updating through domain as a service. It interprets a question, supplies an answer from validated knowledge when possible, executes simulations when numerical evidence is needed, and updates its registry only after verification. The architecture therefore closes the loop from asking and answering to simulating and evolving, while keeping every capability change auditable. Real-environment examples quantified Arctic near-surface trapping, frequency-dependent seasonal surface ducts, bottom-source reliable paths, and multipath vessel tracking. In the localization example, coherent multipath distorted the vessel waveform yet enabled dual-angle ranging; tracking attained 116.72 m RMSE without added noise and 107.53 m at 15 dB per element. These results support evidence-linked open-ended answering and simulation, but their two-dimensional, sparse-channel, and single-realization limitations define the necessary scope of the claim.

## Author Declarations

### *Conflict of Interest*

The authors have no conflicts of interest to disclose.

## Declaration of AI-assisted Research and Drafting

Kimi (Moonshot AI, K3.1 Pro) was used to assist with manuscript drafting and language editing, code development, simulation orchestration, and data analysis. The authors critically reviewed all AI-assisted outputs and take full responsibility for the accuracy, integrity, and originality of the manuscript.

## Data Availability

ETOPO1 and World Ocean Atlas 2018 source data are publicly available from NOAA

(Amante and Eakins, 2009; Locarnini et al., 2018; Zweng et al., 2018).

## Acknowledgments

This work was supported by the National Natural Science Foundation of China (Grant No. 52471366)